\pdfoutput=1
\documentclass[conference]{IEEEtran}
\usepackage{cite}
\usepackage{amsmath,amssymb,amsfonts}
\usepackage{graphicx}
\usepackage{textcomp}
\usepackage{xcolor}
\usepackage{url}
\usepackage{mathtools}
\usepackage{tabularx, booktabs}
\usepackage{microtype}

\begin{document}

\title{Approximate Reverse Indexing for Ephemeral Content Retrieval}

\author{
\IEEEauthorblockN{Joseph Zhu, Nicholas Yang, Hongxi Jin, Haoteng Yin, Hui Miao}
\IEEEauthorblockA{\textit{Google LLC} \\
Mountain View, CA, USA \\
\{zhujo, nicholasyang, hongxijin, haoteng, huimiao\}@google.com}
}

\maketitle

\begin{abstract}
Live streams are available only while a creator is broadcasting, creating a distinct content-retrieval problem for recommendations. Retrieving relevant live streams at scale requires freshness, coverage across long-tail watch histories, and low compute cost. Existing approximate nearest-neighbor (ANN) architectures cannot satisfy all three requirements at once: batch indexes go stale, while streaming scans demand high serving compute. We present Approximate Reverse Indexing (ARI), which exploits the asymmetry between serving query rates and candidate publish rates. At publish time, ARI matches active streams against a shared static seed index and writes them to key-value posting lists, keeping serving compute low while maintaining freshness. To satisfy coverage, ARI adds a 1-NN lookup over the same seed index at query time.
We deployed ARI in YouTube Live's recommendation system, where it more than doubled item hit rate and increased live-stream views by 1.30\% and daily engaged users by 1.16\% over an exact reverse-indexing baseline using five times fewer seeds, while keeping serving compute independent of active corpus size.
\end{abstract}

\begin{IEEEkeywords}
approximate nearest neighbor, inverted index, live stream, cold-start retrieval, content embeddings
\end{IEEEkeywords}

\section{Introduction}\label{sec:intro}
Unlike video-on-demand (VoD) recommendation systems (recsys), which match content to viewers based on user interactions over days or weeks since upload, live streams are ephemeral content and the recsys must retrieve and rank content with low interaction history on the fly. For newly started broadcasts, the recsys often has to explore the stream by distributing it to potential viewers. A common retrieval paradigm is to use approximate nearest-neighbor (ANN) search with multimodal content embeddings to match a viewer's recent watch history against active streams. On multi-format platforms that interleave long-form VoD, short-form vertical clips, and live streams, that history is dominated by VoD and Shorts even when retrieving live broadcasts. Operating this retrieval at production scale with low latency requires satisfying three competing constraints: \emph{minute-level index freshness} to capture newly started streams, \emph{high query coverage} across diverse watch histories, and \emph{compute efficiency} for industry QPS.

Standard ANN architectures fail to satisfy all three constraints simultaneously in production. Static quantized vector indexes~\cite{guo2020accelerating,jegou2011} serve queries cheaply on CPUs, but offline indexing pipelines take $20$--$30\text{~h}$, while live streams often last for a couple of hours. Rebuilding and shipping full forward-index snapshots every few minutes across a large serving fleet is operationally heavy and still couples serving compute to active corpus size. Streaming vector indexes target persistent corpora with gradual drift; under hourly live-stream turnover, continuous updates and deletions degrade the underlying data structures used for fast search~\cite{singh2021freshdiskann,xu2024spfresh}. Maintaining high recall under constant indexing churn therefore forces serving tasks to fall back to in-memory brute-force scans, which demand high CPU allocations and $6$--$8\text{~h}$ of live-update accumulation to repopulate in-memory state whenever tasks restart.

Because serving queries outnumber candidate stream updates by several orders of magnitude, one simple idea is \emph{Exact Reverse Indexing} (ERI). ERI moves nearest-neighbor search over the ephemeral candidate corpus from the serving path to the publish path. Instead of searching active streams on every request, ERI pre-matches new streams to a fixed table of popular historical videos and retrieves candidates by exact watched video ID at serving time.
However, production workloads expose two limitations: (1) ERI fails to handle long-tailed watch histories; and (2) ERI has limited seed-selection flexibility, since curating domain-native live seeds or tuning for safety and diversity degrades exact-ID hit rate, especially on cross-format histories.

\begin{figure}[b]
\centering
\includegraphics[width=\columnwidth]{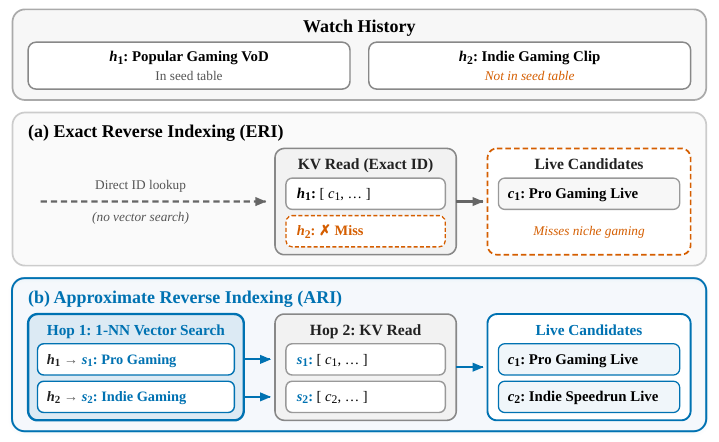}
\caption{Query-time walkthrough of ERI vs.\ ARI. ERI misses long-tail watched items ($h_2$) absent from the seed table, whereas ARI routes every watched item to its nearest live seed before fetching KV posting lists.}
\label{fig:query_walkthrough}
\end{figure}

To overcome these limitations, we present \emph{Approximate Reverse Indexing} (ARI), illustrated in Figure~\ref{fig:query_walkthrough}. ARI keeps ERI's publish-time reverse indexing into time-to-live (TTL) key-value (KV) posting lists. At serving time, it replaces exact video-ID matching with a 1-NN lookup over a static seed index shared with the publish path. This change addresses both limitations. First, routing long-tail watched videos to their nearest seed sustains high coverage with a much smaller seed vocabulary. Second, because queries match seeds in a shared embedding space rather than by exact ID, curating domain-native live seeds or removing and replacing seeds shifts queries to nearby seeds without misses, restoring seed-selection flexibility.

This paper makes three contributions:
\begin{itemize}
    \item We introduce ARI, a two-hop retrieval architecture that shares one static seed index across publish-time KV writes and serving-time 1-NN lookups to handle high-churn corpora and long-tail watch histories (Section~\ref{sec:ari}).
    \item We formalize the tradeoff between viewer demand and corpus coverage via 1-NN cosine-distance metrics, turning seed selection into an offline policy (Sections~\ref{sec:seeding} and~\ref{sec:eval-seeding}).
    \item We evaluate ARI offline and in production on YouTube Live and Shorts, showing that it approaches exhaustive $k$-NN recall and improves live-stream user satisfaction over ERI with $5\times$ fewer seeds (Section~\ref{sec:eval}).
\end{itemize}
\section{Preliminaries}\label{sec:problem}
Live-stream retrieval operates inside a multi-stage funnel~\cite{covington2016deep} where dozens of candidate generators (\emph{nominators}) each return tens of candidates within tens of milliseconds before neural ranking.

Let $\mathbb{V}$ denote the set of all videos on the platform. At any point in time, the recommendation-eligible live corpus $\mathbb{C} \subset \mathbb{V}$ consists of $N = |\mathbb{C}|$ concurrently active live streams. Unlike static VoD catalogs indexed once per day, $\mathbb{C}$ changes continuously as broadcasts start, evolve in topic, and end. Each stream $c \in \mathbb{C}$ must become retrievable within minutes and loses recommendation value once the broadcast ends. A pre-trained multimodal encoder represents each video $v \in \mathbb{V}$ as a unit-normalized $d$-dimensional vector in $\mathbb{R}^d$, with item relevance measured by cosine similarity $\operatorname{sim}(v, v')$. For live corpus $\mathbb{C}$, a streaming inference pipeline samples sliding-window audio-visual segments from active live streams every few minutes and emits updated embeddings at aggregate rate $U$ updates/s. 

On the serving path, the system handles $Q$ viewer requests/s. For ANN retrieval, it represents each viewer $u$ by $H = |\mathbb{W}_u|$ recent engaged watches ($\mathbb{W}_u = \{h_1, \dots, h_H\} \subset \mathbb{V}$) whose pre-computed embeddings are cached in serving memory. In mixed-format feeds, $\mathbb{W}_u$ consists primarily of long- and short-form videos even when retrieving live broadcasts. Given $\mathbb{W}_u$ and a minimum cosine similarity threshold $\tau \in (0, 1)$, the retrieval objective is to return up to $M$ unseen active live streams from $\mathbb{C} \setminus \mathbb{W}_u$ ranked by maximum similarity $\operatorname{score}(c; \mathbb{W}_u) \coloneqq \max_{h_i \in \mathbb{W}_u} \operatorname{sim}(h_i, c)$.
Serving item lookups ($Q \cdot H$) outnumber stream updates ($U$) by $\rho \coloneqq (Q \cdot H) / U \sim 10^3$--$10^5$.

\section{Technical Overview}\label{sec:ari}
\begin{figure*}[t] \centering \includegraphics[width=0.88\textwidth]{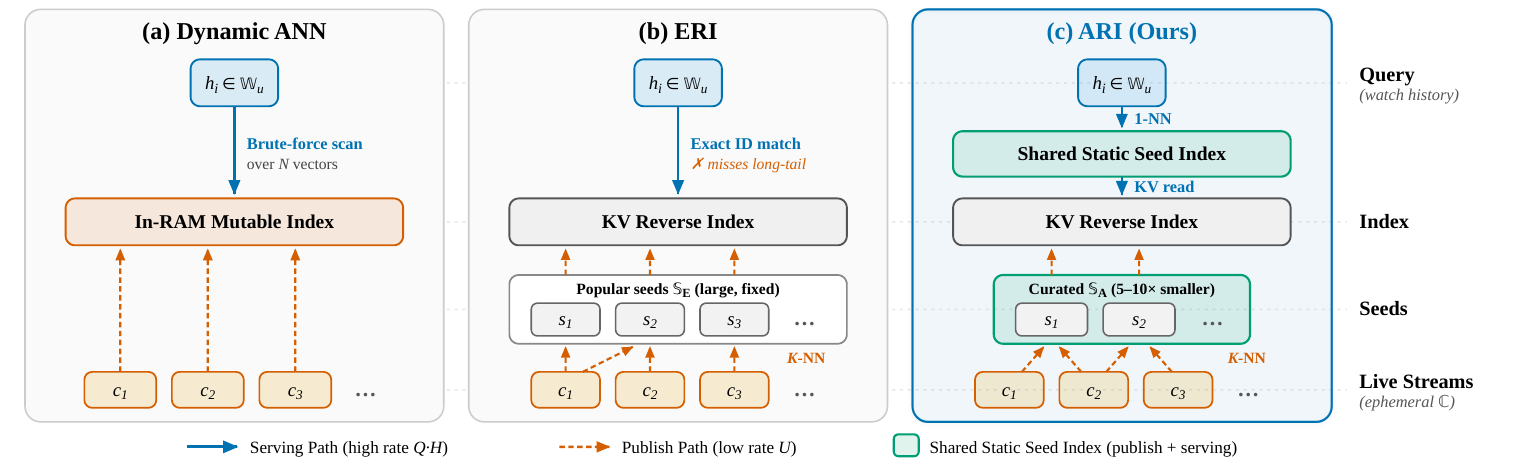} \caption{Architectural overview comparing Dynamic ANN, Exact Reverse Indexing (ERI), and Approximate Reverse Indexing (ARI).} \label{fig:overview} \end{figure*}

Table~\ref{tab:design_space} and Figure~\ref{fig:overview} compare two forward-index baselines against reverse indexing: Static ANN queries a regularly rebuilt quantized index~\cite{guo2020accelerating} that goes stale before most live streams finish (Section~\ref{sec:eval-coverage}), while Dynamic ANN streams embeddings into serving RAM within $1$--$2\text{~min}$ but degrades to brute-force scans under churn (Section~\ref{sec:related}). To avoid both staleness and serving-time scans, we turn to reverse indexing.

\noindent\textbf{Exact Reverse Indexing (ERI).}
To eliminate serving-time scans over $\mathbb{C}$, ERI queries a static index of popular seeds $\mathbb{S}_{\text{E}} \subset \bigcup_u \mathbb{W}_u$ at publish time (rate $U$) for the $K_{\text{rev}}$ nearest seeds $s \in \mathbb{S}_{\text{E}}$ of each active stream $c \in \mathbb{C}$, appending $(c, \operatorname{sim}(c, s))$ to each seed's bounded KV posting list (length $L_{\max}$). At serving time, one batched KV read looks up the watched IDs in $\mathbb{W}_u$. Because only exact ID hits ($h_i \in \mathbb{W}_u \cap \mathbb{S}_{\text{E}}$) return a posting list, long-tail watched items miss completely. That is, for many users where $\mathbb{W}_u \cap \mathbb{S}_{\text{E}} = \emptyset$, no candidates can be returned.

\begin{figure}[t]
\centering
\includegraphics[width=0.92\columnwidth]{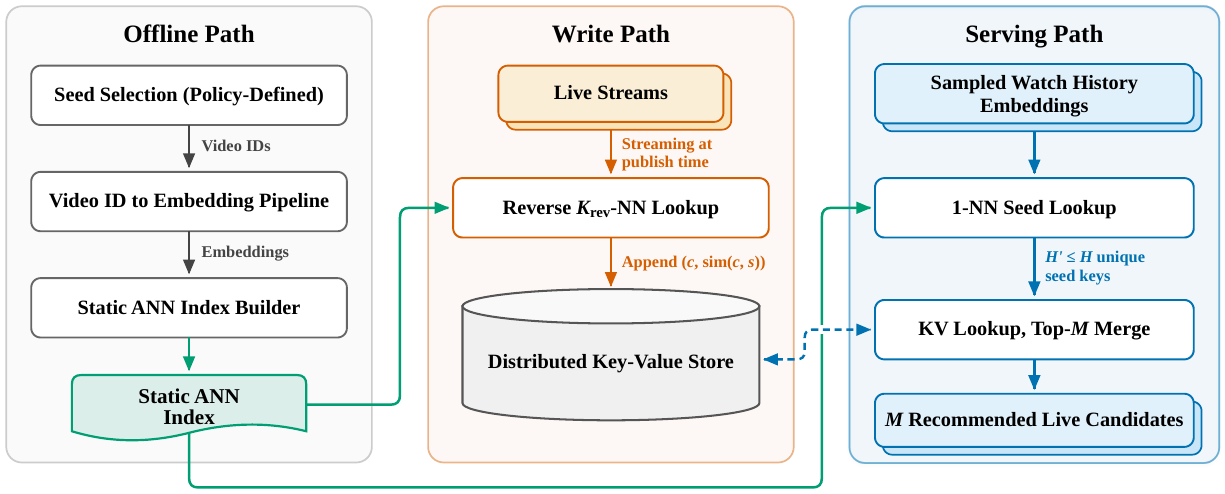}
\caption{System architecture of ARI across offline seed indexing, publish-time ingestion, and two-hop serving.}
\label{fig:ari_arch}
\end{figure}

\smallskip
\noindent\textbf{Approximate Reverse Indexing (ARI).}
To overcome ERI's exact-ID bottleneck, ARI decouples a viewer's watch history from the reverse-index keys by placing a small, static ScaNN~\cite{guo2020accelerating} seed index ($\mathbb{S}_{\text{A}} \subset \mathbb{V}$, $|\mathbb{S}_{\text{A}}| \ll |\mathbb{S}_{\text{E}}|$) between them (Figure~\ref{fig:ari_arch}). Because 1-NN routing does not require exact ID overlap, $\mathbb{S}_{\text{A}}$ can be curated from domain-native live streams and kept $5$--$10\times$ smaller than $\mathbb{S}_{\text{E}}$, while sharing the same static index across publish-time writes and serving-time reads keeps candidate churn isolated to the KV store.

\begin{table*}[t]
\centering
\caption{Comparison of production retrieval architectures over an ephemeral corpus $\mathbb{C}$.}
\label{tab:design_space}
\footnotesize
\setlength{\tabcolsep}{3pt}
\renewcommand{\arraystretch}{1.12}
\begin{tabular*}{\textwidth}{@{\extracolsep{\fill}} l l l l l l l @{}}
\toprule
\textbf{Architecture} & \textbf{Index} & \textbf{Serving Lookup} & \textbf{Freshness} & \textbf{Serving State} & \textbf{Long-Tail} & \textbf{Seed Policy} \\
\midrule
Static ANN & Batch $\mathbb{C}$ & Batch $k$-NN in $\mathbb{C}$ & $20$--$30\text{~h}$ & Stateless & No (stale) & No \\
Dynamic ANN & In-RAM $\mathbb{C}$ & RAM scan in $\mathbb{C}$ & $1$--$2\text{~min}$ & Stateful ($6$--$8\text{~h}$) & Yes & No \\
ERI & Seeds $\mathbb{S}_{\text{E}}$ & ID match ($h_i \in \mathbb{S}_{\text{E}}$) + KV & $2$--$5\text{~min}$ & Stateless & No & No \\
\textbf{ARI (Ours)} & \textbf{Seeds $\mathbb{S}_{\text{A}}$} & \textbf{1-NN in $\mathbb{S}_{\text{A}}$ + KV} & $\mathbf{2\text{--}5\text{~min}}$ & \textbf{Stateless} & \textbf{Yes} & \textbf{Yes} \\
\bottomrule
\end{tabular*}
\end{table*}

\noindent\textbf{Shared Seed Index and Publish-Time Write Path.}
Daily, an offline pipeline selects a seed vocabulary $\mathbb{S} \subset \mathbb{V}$ (writing $\mathbb{S} \coloneqq \mathbb{S}_{\text{A}}$ for brevity) from recent broadcasts according to a configurable policy (Section~\ref{sec:seeding}), extracts seed embeddings, and builds one static quantized ScaNN index in minutes. Exporting this single artifact to both ingestion workers and serving tasks prevents write-read version skew, and because the seed vocabulary shifts gradually day-over-day, daily rollovers preserve posting-list continuity without dual-writing. As live streams start or update, an asynchronous worker queries $\mathbb{S}$ with each active stream $c$ for its $K_{\text{rev}}$ nearest seeds (the \emph{publish-time fan-out}) and writes $(s, c, \operatorname{sim}(c, s))$ to a KV store, retaining at most $L_{\max}$ active candidates per seed ordered by $\operatorname{sim}(c, s)$. When a stream ends, an asynchronous stop event deletes its $(s, c)$ cells and serving tasks filter out ended broadcasts. Every cell also carries a per-entry TTL calibrated to the embedding refresh interval so stale entries expire during compaction. New streams become retrievable within $2$--$5\text{~min}$.

\smallskip
\noindent\textbf{Two-Hop Serving-Time Read Path.}
In Hop~1 of each request, the nominator packs the viewer's $H$ watch-history embeddings into an $H \times d$ matrix batch and issues a single batched 1-NN query over $\mathbb{S}$ ($n_{\text{probe}} = 1$ KV posting list per item; internal partition probes within the static ScaNN index are counted in $c_{\text{1NN}}$, Section~\ref{sec:seeding}):
\begin{equation}
\label{eq:ari_routing}
\hat{s}_i = \arg\max_{s \in \mathbb{S}} \operatorname{sim}(h_i, s), \quad i = 1, \dots, H.
\end{equation}
Matches with $\operatorname{sim}(h_i, \hat{s}_i) < \tau$ are discarded. Because topically related history items often collide on the same seed, the nominator deduplicates the surviving seeds into $\mathbb{S}_u \coloneqq \{\hat{s}_i : h_i \in \mathbb{W}_u,\, \operatorname{sim}(h_i, \hat{s}_i) \ge \tau\}$ of size $H' = |\mathbb{S}_u| \le H$, weighting each seed $s \in \mathbb{S}_u$ by $\alpha_u(s) \coloneqq \max_{h_i \in \mathbb{W}_u :\, \hat{s}_i = s} \operatorname{sim}(h_i, s)$. In Hop~2, the nominator fetches all $H'$ posting lists in one batched KV read, filters out watched or ended streams, scores each candidate $c$ from seed $s \in \mathbb{S}_u$ by $\alpha_u(s) \cdot \operatorname{sim}(s, c)$, deduplicates across seeds by maximum score, and returns the top $M$ candidates (we quantify this two-hop approximation gap in Section~\ref{sec:eval-recall}). Unlike classical inverted-file (IVF) indexes~\cite{jegou2011}, ARI uses wide publish-time fan-out ($K_{\text{rev}}$) to support single-probe serving without vector re-ranking, keeps serving tasks stateless, and uses real videos with metadata as seeds.

\section{Seed Selection Policy and Cost Implications}\label{sec:seeding}
Because 1-NN routing matches watched videos to seeds by embedding proximity rather than exact ID equality, seed selection is no longer restricted to the platform's most-viewed items. This flexibility exposes a tradeoff between satisfying viewers (choosing seeds close to watch history for higher user satisfaction) and satisfying creators (covering the full active corpus to broaden candidate supply and reduce head bias). Let $\operatorname{dist}(v, \mathbb{S}) \coloneqq 1 - \max_{s \in \mathbb{S}} \operatorname{sim}(v, s)$ denote the \mbox{1-NN} cosine distance from item $v \in \mathbb{V}$ to $\mathbb{S}$. We formalize both sides via two average 1-NN distance objectives over viewer demand ($P_{\text{watch}}$, normalized view weights $\tilde{w}_v$) and active supply ($\mathbb{C}$), \emph{viewer cosine distance} ($\mathrm{VCD}$) and \emph{corpus cosine distance} ($\mathrm{CCD}$):
\begingroup\allowdisplaybreaks
 \begin{align}
 \mathrm{VCD}(\mathbb{S}) &\coloneqq \mathbb{E}_{\mathsf{v} \sim P_{\text{watch}}}[\operatorname{dist}(\mathsf{v}, \mathbb{S})] = \!\sum_{v \in \mathbb{V}} \tilde{w}_v \operatorname{dist}(v, \mathbb{S}), \label{eq:wvcd} \\
 \mathrm{CCD}(\mathbb{S}) &\coloneqq \frac{1}{N} \sum_{c \in \mathbb{C}} \operatorname{dist}(c, \mathbb{S}). \label{eq:ccd}
 \end{align}
\endgroup
Alongside $\mathrm{VCD}$ and $\mathrm{CCD}$, we define reverse-index \emph{viewer coverage} at threshold $\tau$ as the demand-weighted fraction of watched items routing into the seed vocabulary ($\operatorname{dist}(v, \mathbb{S}) \le 1 - \tau$ in ARI, or $v \in \mathbb{S}_{\text{E}}$ in ERI), and \emph{corpus coverage} at threshold $\tau$ as the fraction of active streams matching at least one seed ($|\{c \in \mathbb{C} : \max_{s \in \mathbb{S}} \operatorname{sim}(c, s) \ge \tau\}| / N$). Whereas $\mathrm{VCD}$ and $\mathrm{CCD}$ measure average distance to the nearest seed, viewer and corpus coverage measure how many watched items and active streams pass the similarity gate $\tau$. Coverage makes it easy to compare ARI against exact-ID baselines, while $\mathrm{VCD}$ and $\mathrm{CCD}$ remain informative when coverage is close to $100\%$.

Under heavy-tailed viewership, selecting seeds by top views alone packs redundant seeds into viral clusters ($\operatorname{dist}(v, \mathbb{S}) \approx 0$) while leaving sparse regions of $\mathbb{C}$ unanchored, inflating $\mathrm{CCD}$. Whereas ERI cannot prune redundant head seeds without lowering the exact-match probability $P(h_i \in \mathbb{S}_{\text{E}})$, ARI maps queries to a nearby surviving seed (with small $\Delta \mathrm{VCD}$).

\smallskip
\noindent\textbf{Cost Implications of $\mathbb{S}$.}
Because serving lookups outnumber stream updates by $\rho = (Q \cdot H)/U \sim 10^3$--$10^5$, reverse indexing shifts corpus search off the serving path. For a chosen seed vocabulary $\mathbb{S}$, ARI's total compute scales as
\begin{align}
C_{\text{ARI}}(\mathbb{S}) &= U \cdot c_{\text{ann}}(|\mathbb{S}|) + C_{\text{store}}(|\mathbb{S}|) \nonumber \\
&\quad + Q \cdot \bigl(c_{\text{1NN}}(H, |\mathbb{S}|) + c_{\text{kv}}(\mathbb{E}[\mathsf{H}'])\bigr), \label{eq:cost_ari}
\end{align}
where $c_{\text{ann}}(|\mathbb{S}|)$ is publish-time seed search, $C_{\text{store}}(|\mathbb{S}|)$ is KV write, storage, and TTL-compaction cost, $c_{\text{1NN}}(H, |\mathbb{S}|)$ is serving-time 1-NN routing, and $c_{\text{kv}}(\mathbb{E}[\mathsf{H}'])$ is the batched KV lookup over $\mathbb{E}[\mathsf{H}'] \le H$ deduplicated seeds. Unlike Dynamic ANN's $\propto Q H N$ scans, ARI's serving-path compute is independent of active corpus size $N$, and every term shrinks with a smaller $|\mathbb{S}|$. Seed size and composition thus balance seed quality ($\mathrm{VCD}$, $\mathrm{CCD}$) against serving cost (Section~\ref{sec:eval_cost}).

\begin{figure}[t]
\centering
\includegraphics[width=0.94\columnwidth]{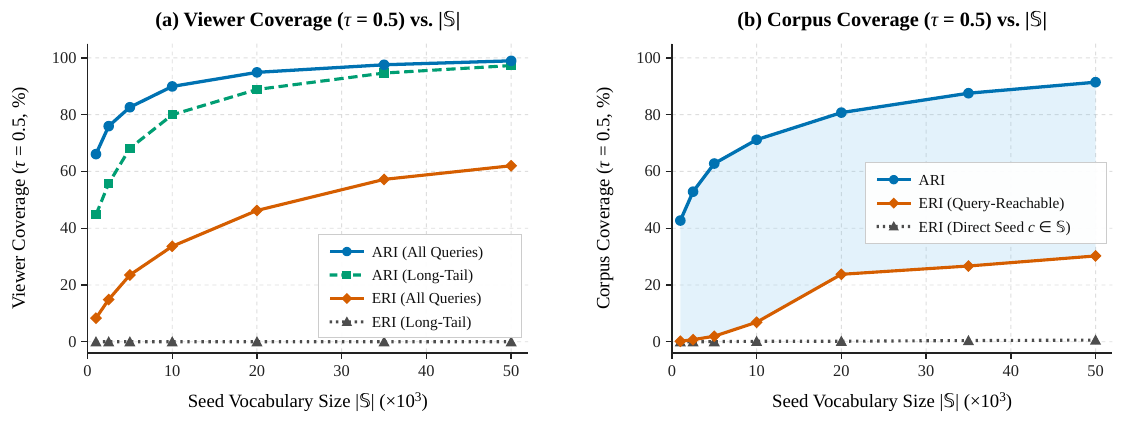}
\caption{Viewer \textbf{(a)} and corpus \textbf{(b)} coverage ($\tau = 0.5$) vs.\ seed vocabulary $|\mathbb{S}|$ with popular seeds; direct matches $c \in \mathbb{S}$ in (b) stay near $0\%$.}
\label{fig:coverage_vs_seeds}
\end{figure}

\section{Evaluation}\label{sec:eval}
We evaluate ARI in two parts. Offline (Section~\ref{sec:eval-setup}), we compare ARI against Static ANN, Dynamic ANN, and ERI on seed scaling and coverage (Section~\ref{sec:eval-coverage}), exhaustive $k$-NN recall (Section~\ref{sec:eval-recall}), and seed selection policies (Section~\ref{sec:eval-seeding}). In addition, we conduct online A/B tests on YouTube Live and Shorts, reporting serving cost and latency (Section~\ref{sec:eval_cost}) as well as recommendation performance (Section~\ref{sec:eval-online}).

\subsection{Experimental Setup}\label{sec:eval-setup}
Our offline benchmark draws from a 30-day YouTube Live snapshot, combining top-viewed slices with an unbiased $20\text{K}$-stream uniform hash sample, each with a unit-normalized $d=256$ multimodal embedding and view counts. Throughout, a \emph{view} is a qualified playback meeting the platform's minimum watch-duration threshold, and a \emph{long-watch} lasts at least $60\text{~s}$. From the unbiased sample, we hold out $N = |\mathbb{C}| = 4{,}200$ active candidates and build $800$ viewer queries of $H = 15$ view-weighted watches from the remaining $15{,}800$ streams. At $K_{\text{rev}} = 35$, this scaled-down pool averages $7.4$ entries per posting list (below $L_{\max} = 50$), whereas production actively exercises the cap. Offline we compute exact nearest neighbors (vs.\ ScaNN~\cite{guo2020accelerating} in production) to isolate ARI's two-hop approximation from quantization error. Unless varied, we use $|\mathbb{S}| = 20\text{K}$, $K_{\text{rev}} = 35$, $L_{\max} = 50$, $\tau = 0.5$, and $M = 50$.

\subsection{Study 1: Seed Vocabulary Scaling and Coverage}\label{sec:eval-coverage}
We first ask how small the seed vocabulary $|\mathbb{S}|$ can be while sustaining high coverage across both head and long-tail watch histories. We evaluate two query sets: \emph{all queries} and a \emph{long-tail} subset containing only less popular streams (ranked below the top $50\text{K}$ by views). Because we test seed sizes up to $50\text{K}$, no long-tail query appears in ERI's seed table.

Forward-index baselines illustrate why reverse indexing is needed. Static ANN retains almost no streams due to a stale index. Conversely, Dynamic ANN indexes $100\%$ of $\mathbb{C}$ directly, matching $83.31\%$ of all queries and $87.81\%$ of long-tail items, and serves as our exhaustive $k$-NN upper bound in Study~2.

Figure~\ref{fig:coverage_vs_seeds} compares reverse-index viewer and corpus coverage across $|\mathbb{S}| \in [1\text{K}, 50\text{K}]$ using view-ranked seeds. Because ERI requires an exact video-ID match, scaling $|\mathbb{S}_{\text{E}}|$ fivefold still leaves over a third of queries unmatched, misses long-tail histories entirely, and exposes less than a third of active streams via query-reachable seeds. Replacing exact IDs with 1-NN routing transforms this scaling curve: ARI with just $10\text{K}$ seeds outperforms ERI with $50\text{K}$ seeds on every metric, and $20\text{K}$ seeds return $\ge 20$ active candidates on $\ge 99.9\%$ of requests. ARI thus decouples seed-index size from coverage: a compact $10\text{K}$--$20\text{K}$ seed index captures over $90\%$ of the achievable coverage headroom while keeping online serving feasible, whereas expanding $|\mathbb{S}|$ beyond $20\text{K}$ yields diminishing returns compared to improving seed composition (Study~3).

\begin{figure}[t]
\centering
\includegraphics[width=0.96\columnwidth]{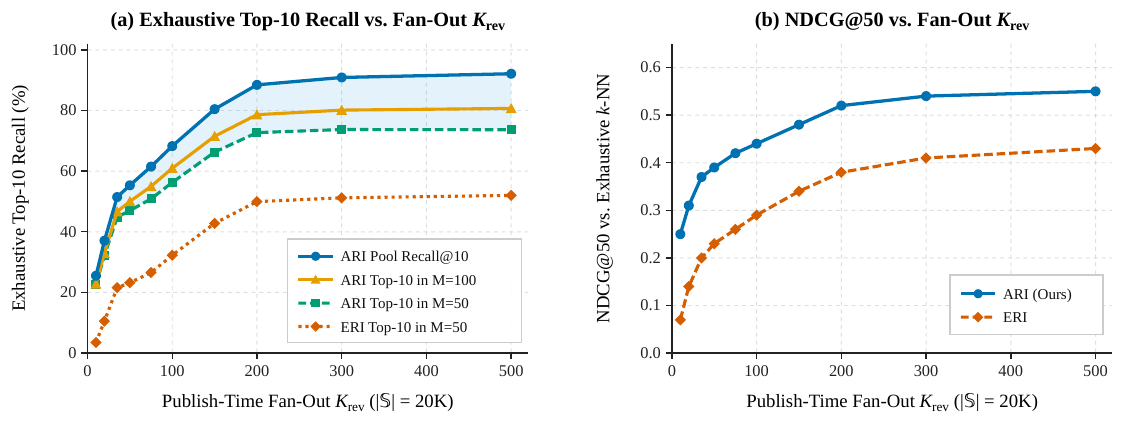}
\caption{Approaching exhaustive $k$-NN by varying publish-time fan-out $K_{\text{rev}}$ ($N = 4{,}200$, $|\mathbb{S}| = |\mathbb{S}_{\text{E}}| = 20\text{K}$, $H = 15$, $L_{\max} = 50$): \textbf{(a)} exhaustive top-10 recovery in the fetched KV pool (pool recall) and in the nominated top-$M$ sets ($M \in \{50, 100\}$), and \textbf{(b)} binary NDCG@50.}
\label{fig:recall_vs_knn}
\end{figure}

\subsection{Study 2: Approaching Exhaustive $k$-NN via Two Knobs}\label{sec:eval-recall}
We next test how closely ARI approximates an exhaustive in-memory $k$-NN scan and which knobs control the gap. Because a candidate nominator feeds a downstream neural ranker rather than picking the final impression alone, we measure how reliably ARI delivers the exhaustive top-10 nearest neighbors into its nominated pool ($M = 50$ and $M = 100$), alongside binary NDCG@50 (over exhaustive top-10) and \emph{pool recall@10}, defined as the fraction of exhaustive top-10 streams present anywhere in the fetched KV posting lists prior to two-hop scalar ranking (i.e., the exact vector re-ranking ceiling).

Figure~\ref{fig:recall_vs_knn} sweeps publish-time fan-out $K_{\text{rev}}$ from $10$ to $500$. The curves reveal that ARI's approximation gap is governed by two independent knobs:
\begin{enumerate}
    \item \emph{Publish-time fan-out ($K_{\text{rev}}$) controls candidate availability:} Widening $K_{\text{rev}}$ improves pool recall@10 past $90\%$ without increasing Hop-1 search cost, whereas ERI stalls far lower due to exact-ID misses.
    \item \emph{Nominator pool size ($M$) and scoring control ranking recovery:} Because ARI ranks candidates with the cheap two-hop product $\alpha_u(s)\cdot\operatorname{sim}(s, c)$ without fetching raw embeddings, some true neighbors in the KV pool drop below rank 50 (the shaded gap in Figure~\ref{fig:recall_vs_knn}a). Widening the nominated pool from $M = 50$ to $M = 100$ recovers roughly half of that gap (reaching over $80\%$ of exhaustive top-10 at high fan-out), while binary NDCG@50 stays consistently well above ERI across all $K_{\text{rev}}$ (Figure~\ref{fig:recall_vs_knn}b).
\end{enumerate}

ARI can therefore approach exhaustive $k$-NN closely by trading publish-time writes ($K_{\text{rev}}$) for recall. In multi-stage funnels with a downstream neural ranker, moderate fan-out paired with $M = 50$--$100$ already captures the high-similarity neighborhood without paying KV bandwidth to fetch embeddings. Deployments that require exact top-$K$ ordering without a neural ranker can reach the $>90\%$ pool recall ceiling by storing quantized vectors alongside IDs in the KV lists, allowing a direct sort.

\begin{figure}[t]
\centering
\includegraphics[width=0.96\columnwidth]{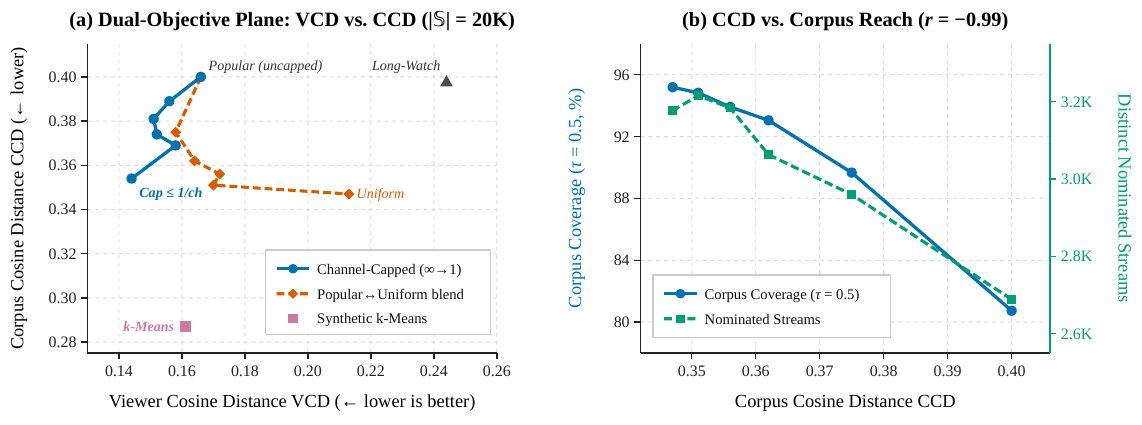}
\caption{Seed selection tradeoffs at $|\mathbb{S}| = 20\text{K}$ ($K_{\text{rev}} = 35$, $L_{\max} = 50$): \textbf{(a)} $\mathrm{VCD}$ vs.\ $\mathrm{CCD}$ across a Popular$\leftrightarrow$Uniform blend ($\beta \in [1, 0]$) and per-channel capping ($\infty \to 1$ seed/channel); \textbf{(b)} $\mathrm{CCD}$ vs.\ corpus coverage ($\tau = 0.5$) and distinct active streams nominated.}
\label{fig:seed_tradeoff}
\end{figure}

\begin{table}[t]
\centering
\caption{Offline seed selection policies ($|\mathbb{S}|=20\text{K}$, $K_{\mathrm{rev}}=35$, $L_{\max}=50$): unique seed channels, $\mathrm{VCD}$, $\mathrm{CCD}$, corpus coverage ($\tau = 0.5$), distinct nominated streams (of $4{,}200$), and exhaustive top-10 recall in $M=50$ ($\mathrm{R10@50}$).}
\label{tab:seed_policy}
\footnotesize
\setlength{\tabcolsep}{1.5pt}
\renewcommand{\arraystretch}{1.06}
\begin{tabular*}{\columnwidth}{@{\extracolsep{\fill}} l r r r r r r @{}}
\toprule
\textbf{Seed Policy} & \textbf{Ch.} & \textbf{VCD}$\,\downarrow$ & \textbf{CCD}$\,\downarrow$ & \textbf{Corp.\ Cov.} & \textbf{Nom.} & \textbf{R10@50} \\
\midrule
Popular (Views) & $4{,}497$ & $0.166$ & $0.400$ & $80.7\%$ & $2{,}689$ & $44.8\%$ \\
Cap $\le 1$/ch & $\mathbf{20{,}000}$ & $\mathbf{0.144}$ & $0.354$ & $93.2\%$ & $3{,}044$ & $\mathbf{65.0\%}$ \\
Pop.+Unif.\ ($60/40$) & $8{,}436$ & $0.164$ & $0.362$ & $93.0\%$ & $3{,}063$ & $47.3\%$ \\
Long-Watch ($\ge 60\text{~s}$) & $4{,}666$ & $0.244$ & $0.398$ & $80.6\%$ & $2{,}768$ & $39.9\%$ \\
Uniform Random & $12{,}714$ & $0.213$ & $0.347$ & $95.2\%$ & $\mathbf{3{,}177}$ & $56.3\%$ \\
$k$-Means (Synth.) & --- & $0.161$ & $\mathbf{0.287}$ & $\mathbf{99.2\%}$ & --- & --- \\
\bottomrule
\end{tabular*}
\end{table}

\subsection{Study 3: Seed Selection with VCD and CCD}\label{sec:eval-seeding}
Online A/B testing of every candidate seed policy is slow, and thresholded viewer coverage ($\tau = 0.5$) alone is too coarse: at $|\mathbb{S}| = 20\text{K}$, nearly every real-video policy saturates in $93\%$--$99\%$. We therefore test whether continuous $\mathrm{VCD}$ and $\mathrm{CCD}$ expose tradeoffs and predict retrieval behavior.

To test the viewer-vs.-corpus tradeoff directly, we sweep two simple seed policy families (Figure~\ref{fig:seed_tradeoff} and Table~\ref{tab:seed_policy}): (1) a \emph{Popular$\leftrightarrow$Uniform blend} varying the fraction $\beta \in [1, 0]$ of top-view vs.\ uniformly sampled seeds, and (2) \emph{per-channel capping} on top-view seeds ($\max \in \{\infty, 10, 5, 3, 2, 1\}$ seeds per channel), alongside pure \emph{Long-Watch} ($\ge 60\text{~s}$) and unweighted \emph{Spherical $k$-Means} as a synthetic lower bound.

Figure~\ref{fig:seed_tradeoff}b shows why $\mathrm{CCD}$ matters operationally: across the blend frontier, lower $\mathrm{CCD}$ correlates tightly ($r = -0.99$) with both corpus coverage and the number of distinct active live streams nominated across viewer queries (expanding exposed streams by up to $+19.6\%$). Yet Figure~\ref{fig:seed_tradeoff}a shows that optimizing supply coverage naively is costly: pushing all the way to \emph{Uniform Random} lowers $\mathrm{CCD}$ while spiking $\mathrm{VCD}$, and pure \emph{Long-Watch} degrades $\mathrm{VCD}$ and $\mathrm{R10@50}$ even further.

Per-channel capping (\emph{Channel-Capped}, Figure~\ref{fig:seed_tradeoff}a) improves both metrics at once. Uncapped popularity packs $20\text{K}$ seeds into fewer than $4{,}500$ viral channels, wasting vocabulary slots on near-duplicate embeddings. Capping at one seed per channel moves \emph{down-and-left}, reducing both $\mathrm{VCD}$ and $\mathrm{CCD}$, expanding corpus coverage and distinct nominated streams, and increasing $\mathrm{R10@50}$ by $+20.2$ percentage points at fixed fan-out (Table~\ref{tab:seed_policy}), roughly equivalent to quadrupling publish-time fan-out for free. While synthetic \emph{Spherical $k$-Means} achieves an even lower $\mathrm{CCD}$, synthetic centroids lack video IDs and creator metadata (omitted from KV nomination in Table~\ref{tab:seed_policy}), making real-video seeds the practical choice.

Thus, $\mathrm{VCD}$ and $\mathrm{CCD}$ act as pre-launch guardrails: lower $\mathrm{CCD}$ expands reach while bounded $\mathrm{VCD}$ protects relevance.

\begin{table}[t]
\centering
\caption{Production fresh ($1$--$5\text{~min}$) retrieval on YouTube Live (compute normalized to ARI Hop-1 search; p95: per-hop sum; Hit Rate: Hop-1 seed match).}
\label{tab:cost_comparison}
\footnotesize
\setlength{\tabcolsep}{2.0pt}
\renewcommand{\arraystretch}{1.12}
\begin{tabular*}{\columnwidth}{@{\extracolsep{\fill}} l r r r r r @{}}
\toprule
\textbf{Method} & \textbf{Search} & \textbf{KV $\Delta$} & \textbf{Net $\Delta$} & \textbf{p95} & \textbf{Hit Rate} \\
\midrule
ERI & $0$ & Base & Base & $<3\text{~ms}$ & $23.0\%$ \\
\textbf{ARI} & $\mathbf{1.00\times}$ & $\mathbf{-0.63\times}$ & $\mathbf{+0.37\times}$ & $\mathbf{<10\text{~ms}}$ & $\mathbf{48.9\%}$ \\
\bottomrule
\end{tabular*}
\end{table}

\subsection{Production Serving Cost and Latency}\label{sec:eval_cost}
We next evaluate production serving costs on YouTube Live (Table~\ref{tab:cost_comparison}) and Shorts in relative serving compute (normalized to ARI's Hop-1 search cost). Because $\rho \sim 10^3$--$10^5$, publish-time search ($U \cdot c_{\text{ann}}$) is negligible relative to serving.

\emph{Why ARI beats Dynamic ANN at scale:} Because Dynamic ANN scans scale linearly with active streams ($\propto Q H N$), brute-force scans over YouTube Live require far more compute than ARI's 1-NN lookup over a small static seed index, and grow with traffic and corpus peaks, while ARI is independent of $N$.

\emph{How shrinking $|\mathbb{S}|$ offsets Hop-1 ANN cost vs.\ ERI:} Although Hop-1 1-NN search ($c_{\text{1NN}}$ in~\eqref{eq:cost_ari}) adds online compute cost, higher hit rate and $5\times$ seed compression yield large KV savings. Whereas ERI queries up to $H_{\text{E}} = 50$ watched IDs per request to sustain hit rate, ARI samples only $H = 15$ items (mean $14.9$) that Hop-1 gating ($\tau = 0.5$) and deduplication reduce to $\mathbb{E}[\mathsf{H}'] = 7.3$ unique seeds ($0.49\times$, or $0.39\times$ at $10\times$ compression). That KV read reduction offsets $63\%$ of Hop-1 compute while more than doubling item hit rate on cross-format histories (Table~\ref{tab:cost_comparison}). Cross-format VoD/Shorts-to-live shift makes production per-item hit rate lower than same-format offline coverage, while request coverage remains $98.9\%$. In online A/B tests on YouTube Shorts, scaling ERI across two cold-start stages over a million-scale fresh pool~\cite{wang2023fresh} strained KV storage; fivefold seed and fan-out compression under ARI cut shared KV compute by $2.25\%$ and $3.05\%$ at neutral CPU and neutral-to-positive user satisfaction.

\emph{Latency within nominator budgets:} On YouTube Live, batched Hop~1 and Hop-2 in-memory KV reads keep combined p95 latency under $10\text{~ms}$ (Table~\ref{tab:cost_comparison}), well within the nominator budget.

\begin{table}[t]
\centering
\caption{A/B results of ARI over ERI on YouTube Live (all $p < 0.05$).}
\label{tab:online_ab}
\footnotesize
\setlength{\tabcolsep}{4.0pt}
\renewcommand{\arraystretch}{1.1}
\begin{tabularx}{\columnwidth}{@{}X r r@{}}
\toprule
\textbf{Production Feed} & \textbf{Live-Stream Views} & \textbf{Engaged Users} \\
\midrule
Live Overall & $\mathbf{+1.30\%}$ & $\mathbf{+1.16\%}$ \\
Dedicated Live Feed & $\mathbf{+1.46\%}$ & --- \\
Mixed-Format Feed & $\mathbf{+1.23\%}$ & --- \\
\bottomrule
\end{tabularx}
\end{table}

\subsection{Online Production Experiments}\label{sec:eval-online}
We validated ARI in 14-day user-diverted A/B tests against production ERI across tens of millions of daily active users on YouTube Live, pairing 1-NN routing ($\tau = 0.5$) with domain-native live seeds over $5\times$ fewer seeds. We measured core user-satisfaction metrics (Live-Stream Views and daily Engaged Users) across the Dedicated Live Feed and Mixed-Format Feed (Table~\ref{tab:online_ab}), alongside cold-start live-stream views and creator diversity. Overall, ARI increased Live-Stream Views by $+1.30\%$ and daily Engaged Users by $+1.16\%$, with consistent gains on both feeds. Reflecting ARI's long-tail coverage, cold-start live-stream views grew most strongly: $+6.69\%$ for logged-out users and $+2.70\%$ for new users. Because 1-NN routing decouples candidate matching from historical seed popularity without collapsing hit rate, ARI also broadened exposure beyond viral head channels, reducing top-$100$ creator impression concentration by $2.49\%$ ($1.72\%$ for top-$500$).

Online ablations within ARI confirmed Study~3's guardrails. Replacing half the view-ranked seeds with niche long-watch seeds increased session duration per view by $+4.8\%$ ($54.4\%$ of routed traffic), but higher $\mathrm{VCD}$ shifted nominations toward smaller streams ($-23.7\%$ average concurrent viewers) and reduced 10-min engaged users by $0.77\%$. Relaxing Hop-1 gating from $\tau = 0.5$ to $0.35$ admitted noisier matches and reduced click-through rate by $0.37\%$. Thus, ARI improves user satisfaction, cold-start discovery, and creator diversity when paired with $\mathrm{VCD}$ and $\tau$ guardrails.

\section{Related Work}\label{sec:related}
\noindent\textbf{Inverted-File Indexes and Redundant Assignment.}
Inverted-file (IVF) indexes partition vectors into Voronoi cells around coarse centroids~\cite{jegou2011,babenko2015inverted,johnson2021billion}. Under single-centroid assignment, quantizer boundary errors degrade single-probe recall ($n_{\text{probe}}=1$), forcing deployments to probe dozens of lists ($n_{\text{probe}} \in [32, 64]$) and re-rank candidate vectors at query time~\cite{guo2020accelerating,jegou2011,johnson2021billion}. SPANN~\cite{chen2021spann}, SOAR~\cite{sun2023soar}, and RAIRS~\cite{yang2026rairs} cut query probes via multi-centroid assignment during index build. ARI likewise trades write replication for query pruning, but differs in three ways: (1)~SPANN, SOAR, and RAIRS partition a static candidate corpus, whereas ARI routes across three distinct populations (watch history, curated seeds, and live streams); (2)~they re-rank vectors in each probed list, whereas ARI fans each stream out to tens to hundreds of seeds (e.g., $K_{\text{rev}} = 35$) for $n_{\text{probe}}=1$ serving without re-ranking; and (3)~ARI stores posting lists as TTL KV pairs, not static arrays.

\smallskip
\noindent\textbf{Streaming Vector Indexes Under High Churn.}
Graph indexes such as HNSW~\cite{malkov2020efficient} degrade under tombstoned deletions unless rebuilt~\cite{singh2021freshdiskann}. FreshDiskANN~\cite{singh2021freshdiskann}, SPFresh~\cite{xu2024spfresh}, Milvus~\cite{wang2021milvus}, and BlendHouse~\cite{blendhouse2025icde} amortize updates via background graph merges, in-place partition rebalancing, or log-structured merge-tree (LSM) segment compaction, targeting persistent corpora with gradual drift (e.g., $1\%$ daily updates~\cite{xu2024spfresh}). When most of the active live streams finish within hours, continuous rewiring and compaction amplify writes and inflate tail latency during ingestion bursts~\cite{singh2021freshdiskann,xu2024spfresh,wang2021milvus,blendhouse2025icde}. Recent systems mitigate consolidation spikes via in-place graph deletion (IP-DiskANN~\cite{xu2025ipdiskann}) or adaptive partitioning (Quake~\cite{mohoney2025quake}), but remain stateful forward indexes without offline seed curation. In industrial recommendation, Streaming VQ~\cite{bin2025streamingvq} continuously updates its quantization codebooks online alongside model training. ARI instead freezes a static real-video seed index on top of TTL-expiring KV lists, avoiding codebook drift and keeping serving stateless.

\smallskip
\noindent\textbf{Pivot Indexing, Reverse $k$-NN, and Cold-Start Retrieval.}
From a database perspective, ARI's publish-time posting lists materialize an approximate bichromatic reverse $k$-nearest-neighbor relation~\cite{korn2000influence,kang2010incremental} and continuous sliding-window top-$k$ view~\cite{mouratidis2006continuous} anchored on fixed reference pivots~\cite{chavez2001searching,bustos2003pivot}. Unlike metric inverted files~\cite{amato2008approximate} that score pivot permutations at query time or 1-to-1 semantic caches~\cite{fu2023gptcache}, ARI pairs wide publish-time fan-out with 1-NN reads to map each watched item 1-to-many to expiring live candidates without vector verification. In recsys, item-to-item collaborative tables~\cite{linden2003amazon} offer sub-$10\text{~ms}$ KV reads but amplify popularity bias~\cite{abdollahpouri2017controlling} and miss cold-start streams lacking interaction history~\cite{wang2023fresh}. ARI preserves single-round-trip KV serving for downstream live and fresh rankers~\cite{wang2023fresh,chen2022weighing,gu2026multiobjective,lu2025liveforesighter}.

\section{Conclusion}\label{sec:conclusion}
We presented Approximate Reverse Indexing (ARI), a retrieval architecture for ephemeral live streams that delivers minute-level freshness, long-tail watch-history coverage, and low serving compute simultaneously. Exploiting the asymmetry between serving queries and stream updates, ARI shares one compact static seed index between publish-time reverse indexing into TTL-managed KV lists and serving-time 1-NN routing. This keeps serving stateless and independent of active corpus size while turning seed selection into an offline policy guided by $\mathrm{VCD}$ and $\mathrm{CCD}$. Offline and production evaluations on YouTube Live and Shorts validate ARI at scale: it approaches exhaustive $k$-NN recall, more than doubles item hit rate, and increases live-stream views by $+1.30\%$ and daily engaged users by $+1.16\%$ over exact reverse indexing with $5\times$ fewer seeds. Requiring only a shared item-to-item embedding space, high read-write asymmetry, and a KV store, ARI complements user-to-item two-tower models and generalizes to breaking news, short-form media, and ephemeral inventory. Conversely, Static ANN suffices when daily freshness is acceptable, and Dynamic ANN fits workloads with small $N$ or low $Q$.

\section*{AI-Generated Content Acknowledgment}
The authors used Google Gemini for prose and style editing across
all sections, visual styling of author-created Figures~\ref{fig:query_walkthrough}--\ref{fig:seed_tradeoff}, literature
discovery in Section~\ref{sec:related}, and simulated peer-review feedback. All system
design, implementation, and experiments were performed entirely by the authors,
who verified all text, figures, results, and citations and take full
responsibility for the content.

\IEEEtriggeratref{13}

\end{document}